\documentclass[twocolumn]{aastex701}
\usepackage{amsmath}
\usepackage{capt-of}
\usepackage{CJKutf8}
\DeclareRobustCommand{\cnname}[1]{\begin{CJK*}{UTF8}{gbsn}\upshape#1\end{CJK*}}

\newcommand{\grp}{G-G_{\rm RP}}
\newcommand{\bprp}{G_{\rm BP}-G_{\rm RP}}

\newcommand{\Tstar}{T_{\rm eff}}
\newcommand{\FeH}{[\mathrm{Fe/H}]}
\newcommand{\Gaia}{\textit{Gaia}}
\shorttitle{Gaia DR4 Color Corrections}
\shortauthors{Xu and Yuan}

\begin{document}

\title{Magnitude-dependent Color Corrections for Gaia DR4 from LAMOST and DESI Spectroscopy}

\author[0000-0003-3535-504X]{Xu Shuai (\cnname{徐帅})}
\affiliation{Institute for Frontiers in Astronomy and Astrophysics, Beijing Normal University, Beijing 102206, China}
\affiliation{School of Physics and Astronomy, Beijing Normal University, Beijing 100875, China}
\email{xushuai@mail.bnu.edu.cn}

\author[0000-0003-2471-2363]{Haibo Yuan (\cnname{苑海波})}
\affiliation{Institute for Frontiers in Astronomy and Astrophysics, Beijing Normal University, Beijing 102206, China}
\affiliation{School of Physics and Astronomy, Beijing Normal University, Beijing 100875, China}
\email{yuanhb@bnu.edu.cn}

\correspondingauthor{Haibo Yuan}
\email{yuanhb@bnu.edu.cn}

\author[orcid=0000-0002-9824-0461]{Lin Yang (\cnname{杨琳})}
\affiliation{Department of Cyber Security, Beijing Electronic Science and Technology Institute, Beijing 100070, People's Republic of China}
\email{yanglin@besti.edu.cn}

\author[0000-0002-3651-0681]{Zexi Niu (\cnname{牛泽茜})}
\affiliation{School of Astronomy and Space Science, University of Chinese Academy of Sciences, Beijing 100049, People's Republic of China}
\affiliation{National Astronomical Observatories, Chinese Academy of Sciences, Beijing 100101, People's Republic of China}
\email{niuzexi@ucas.ac.cn}

\begin{abstract}
We apply stellar color regression (SCR) to nearly one million well selected stars from LAMOST DR12 and DESI DR1 to map and correct magnitude-dependent systematics in the integrated \Gaia\ Data Release 4 (DR4) colors.
Their complementary magnitude coverage lets us trace fine-scale variations over $10\le G\le19$.
We deredden $\grp$ and $\bprp$ using DR4 extinction coefficients calibrated with the star-pair method, and we scale the reddening by the foreground dust fraction from a three-dimensional dust map.
LAMOST stars at $13.3<G<13.7$ set the SCR reference scale; we transfer it to DESI by recalibrating DESI intrinsic-color relations with stars at $16<G<17$.
Relative to the SCR predictions, both colors show redward offsets at the bright end ($G<12$), which decrease as $G$ increases from 10 to 12, and remain nearly zero over $12\lesssim G\lesssim14$, with a small discontinuity in $\grp$ near $G\simeq13$, associated with a change in the observing configuration.
At fainter magnitudes, the redward offset in $\grp$ increases over $14\lesssim G\lesssim15.5$ and decreases over $15.5\lesssim G\lesssim18$, while the offset in $\bprp$ generally increases with $G$.
At $G\gtrsim18$, both redward offsets increase sharply, reaching maximum of $\simeq6.6$ and $\simeq17.4$~mmag in $\grp$ and $\bprp$, respectively.
We provide magnitude-dependent additive corrections over $10\le G\le19$ that homogenize the DR4 relative color scale; after zero-point matching, they agree with an independent Landolt-based calibration to within 1~mmag over $11<G<18$.
The corrected colors improve the reliability of applications that depend on sub-percent photometry, including extinction mapping, stellar-parameter inference, unresolved-binary searches, and studies of Galactic stellar populations.
\end{abstract}


\section{Introduction}\label{sec:introduction}

\Gaia\ Data Release 4 (DR4) provides photometry for 2.8~billion sources from the first 66~months of the mission \citep{GaiaDR4}. Metallicity estimates that rely on the \Gaia\ color--color locus are sensitive to systematic color errors of only a few millimagnitudes \citep{Xu2022}. For stars with similar intrinsic properties, magnitude-dependent color offsets can therefore masquerade as a metallicity trend with distance.

Stellar color regression (SCR) uses spectroscopic estimates of effective temperature, surface gravity, and metallicity to predict intrinsic stellar colors \citep{Yuan2015SCR}. Applying SCR to LAMOST spectra, \citet{Niu2021DR2} reported systematic variations of \(\grp\) and \(\bprp\) with \(G\) in \Gaia\ DR2, including discontinuities associated with changes in the instrument configuration. Improvements in the photometric processing for Early Data Release~3 (EDR3) mitigated several of these features \citep{Riello2021,Fabricius2021}, but both colors retained a magnitude dependence over \(9.5<G<17.5\) \citep{Niu2021EDR3}. Independent calibrations based on Landolt standards likewise revealed residual magnitude trends \citep{Yang2021}.

DR3 enabled direct comparisons between integrated magnitudes from the blue and red photometers (BP and RP) and synthetic magnitudes derived from the corresponding low-resolution spectra (XP) \citep{GaiaDR3,Huang2024Spatial}. The XP spectra themselves exhibit systematic errors that depend on magnitude and spectral shape \citep{Huang2024XP}. In DR4, the calibration of the integrated photometry treats magnitude and color jointly \citep{Busso2026}. Even so, integrated and synthetic BP magnitudes still disagree, particularly for faint red stars \citep{Fabricius2026}. Because the two products follow different calibration paths \citep{Montegriffo2026DR4Doc}, their comparison alone cannot determine how much of the discrepancy originates in the integrated colors.

In this Letter, we apply the SCR method to LAMOST DR12 and DESI DR1 spectroscopy to quantify and correct magnitude-dependent systematic errors in the integrated \Gaia\ DR4 colors. Section~\ref{sec:data} describes the data and method. In Section~\ref{sec:results}, we derive color corrections from main-sequence (MS) stars, examine their effects on the MS locus at fixed metallicity, and compare our results with those obtained using Landolt standards. Section~\ref{sec:summary} summarizes our main findings.

\section{Data and Methods}\label{sec:data}

We cross-match LAMOST(\citealt{cui2012,Zhao2012,Luo2015,xu2026}) DR12 and DESI DR1 (\citealt{desi_dr1,desi2026stellar}) with \Gaia\ DR4, using LAMOST to characterize the bright regime and DESI to extend the analysis to fainter magnitudes. For both samples, we require \(\mathrm{RUWE}<1.4\), \(|b|>20^\circ\), \(|Z|>0.2\)~kpc, and \(E(B-V)<0.03\)~mag, where $d=1/\varpi$, $Z=d\times sinb$ and \(E(B-V)\) is taken from the \citet[hereafter SFD]{Schlegel1998} map.
For each star we retain the spectrum with the highest signal-to-noise ratio (S/N). We select LAMOST stars with \(9.5<G<17.5\) and \(g\)-band \(\mathrm{S/N}>20\), and DESI stars with \(12\leq G\leq19\), red-arm \(\mathrm{S/N}>10\), and \(0\leq v\sin i<30\)~km~s\(^{-1}\). We further require flux \(\mathrm{S/N}>100\) in each \Gaia\ band for LAMOST and \(>50\) for DESI.

For the SCR analysis, we select MS stars in both surveys with \(4500~{\rm K}<\Tstar<7500~{\rm K}\), \(-3\leq\FeH<0.8\), \(\log g>\min\!
\left[4.15,\,3.28+0.000335\,(7500-\Tstar)\right]\), as the MS boundary used in \citet{Niu2021DR2}.

We determine the DR4 extinction coefficients by comparing LAMOST stars with similar atmospheric parameters but different reddenings \citep{Yuan2013,Sun2022,ZhangYuan2023}. For each target, we estimate intrinsic colors from lightly reddened control stars. Using targets with \(E(B-V)>0.05\)~mag, we then fit extinction coefficients as functions of \(\Tstar\) and \(E(B-V)\). The calibration sample and fitted relations are described in Appendix~\ref{app:reddening}. 

Even for nearby stars with $|Z|>0.2\,\mathrm{kpc}$, part of the SFD dust column may lie behind the star \citep{Yuan2013,guo2021,zhang2026}. We therefore estimate the foreground reddening using the three-dimensional dust map of \citet{Wang2025Dust}. Let $E_{\rm W}(d)$ denote the cumulative reddening out to distance $d$, and let $d_{\max}$ be the maximum reliable distance along that sightline in \citet{Wang2025Dust}. For both SCR reference and target stars, we adopt
\[
E(B-V)_\star =
\begin{cases}
E(B-V)_{\rm SFD}\,\dfrac{E_{\rm W}(d)}{E_{\rm W}(d_{\max})}, & d\le d_{\max},\\[5pt]
E(B-V)_{\rm SFD}, & d> d_{\max}.
\end{cases}
\]
For each color $C\in\{\grp,\,\bprp\}$, we then compute the dereddened color using the foreground-adjusted reddening $E(B-V)_\star$:
\begin{equation}
C_0 = C - E(B-V)_\star\,R_C\!\left(\Tstar, E(B-V)_\star\right).
\label{eq:dered}
\end{equation}

Following \citet{Xu2022}, we fit the BP/RP flux-excess factor \((F_{\rm BP}+F_{\rm RP})/F_G\) as a function of \((\bprp)_0\) and \(\FeH\) in 1~mag-wide bins of \(G\).
We reject stars lying more than \(3\sigma\) from the fitted ridge to exclude stars with poor photometry. After these cuts, 389{,}828 LAMOST and 587{,}589 DESI stars remain, with partial overlap between the samples.

For \(C\in\{\grp,\,\bprp\}\), we define the SCR residual as the difference between the predicted intrinsic color \(\widehat C_0\) and the dereddened observed color \(C_0\),
\begin{equation}
  r_C = \widehat C_0 - C_0.
  \label{eq:residual}
\end{equation}
so that negative \(r_C\) indicates that a star is redder than predicted.

We restrict the LAMOST reference sample to \(13.3<G<13.7\) to minimize variations in the photometric zero point \citep{Niu2021EDR3}. We model each intrinsic color as a linear function of \((\Tstar,\FeH,\log g)\) within parameter-space cells of width \((300~{\rm K},0.2,0.3)\).
We use these fits to predict intrinsic colors at other magnitudes. To avoid selection on observed colors (and their photometric errors), we divide the sample into four groups based on predicted $(G_{BP}-G_{RP})_0$. We label the groups by their median $(G_{BP}-G_{RP})_0$: MS 0.66, MS 0.78, MS 0.91, and MS 1.11 for the LAMOST sample and MS 0.67, MS 0.78, MS 0.93, and MS 1.16 for the DESI sample.

For each group, we compute the median \(r_C\) in 0.05~mag bins of \(G\) after one round of \(3\sigma\) clipping. We smooth these median residuals versus \(G\) using locally weighted scatterplot smoothing (LOWESS) \citep{Cleveland1979}, retaining only bins with at least 20 stars after clipping, and preserve the relative offsets between groups.

Because LAMOST and DESI may yield systematically different atmospheric parameters for stars in common, we fit the DESI intrinsic-color relations independently. We select DESI reference stars with \(16<G<17\) and apply the LAMOST corrections (Section~\ref{sec:results}) to their dereddened observed colors to place both surveys on a common color scale. These corrected colors are used only when fitting the DESI relations.
SCR residuals for all DESI stars (including the reference stars) are computed from the original, uncorrected dereddened observed colors.

\section{Results and Discussion}\label{sec:results}

\begin{figure*}[!t]
\centering
\includegraphics[width=1\textwidth]{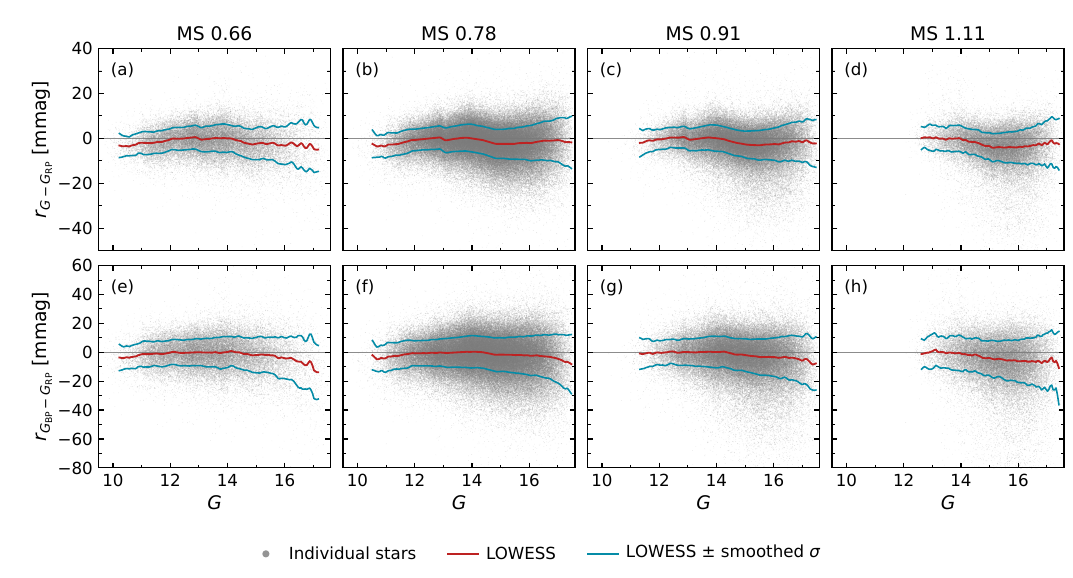}
\caption{Magnitude dependence of the SCR residuals in $G-G_{\rm RP}$ (top) and $G_{\rm BP}-G_{\rm RP}$ (bottom) for LAMOST sample. Gray points denote individual stars, red curves are the LOWESS fits, and cyan curves mark the LOWESS fits $\pm$ the smoothed residual dispersion.}
\label{fig:lamost-residuals}
\end{figure*}

\begin{figure*}[!t]
\centering
\includegraphics[width=1\textwidth]{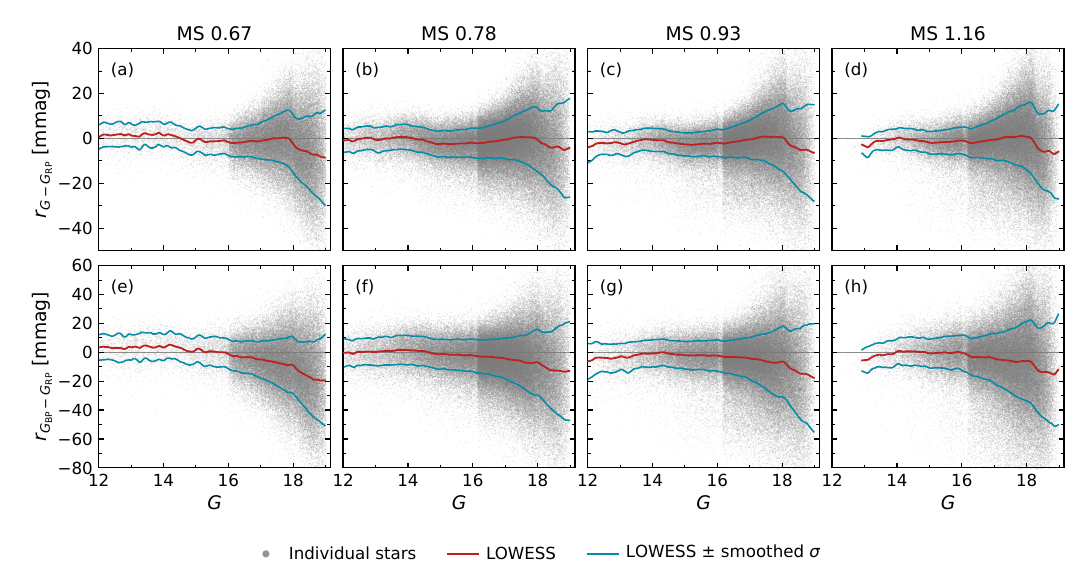}
\caption{Same as Figure~\ref{fig:lamost-residuals}, but for the DESI sample.}
\label{fig:desi-residuals}
\end{figure*}

Figures~\ref{fig:lamost-residuals} and \ref{fig:desi-residuals} show the SCR residuals for LAMOST and DESI, respectively. Each column corresponds to the same predicted color interval in both surveys.
The four subsamples show increasingly negative residuals toward fainter magnitudes in both colors, implying that faint stars are systematically redder than predicted from their atmospheric parameters.
The effect is stronger in \(\bprp\) than in \(\grp\), especially at the faint end.

\begin{figure*}[!t]
\centering
\includegraphics[width=0.88\textwidth]{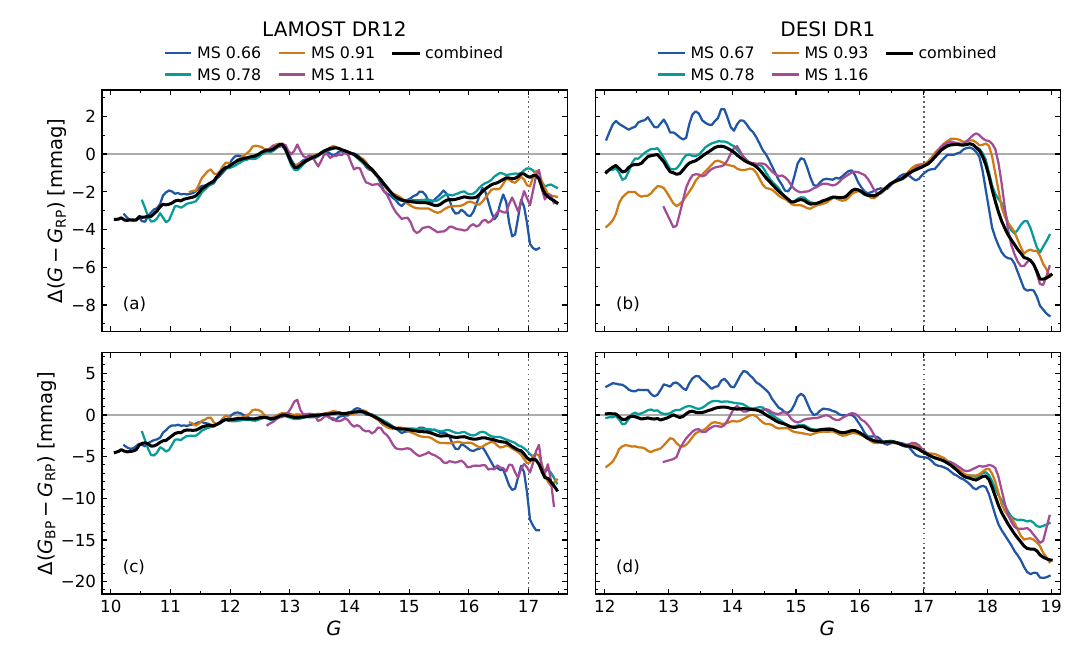}
\caption{Magnitude-dependent color corrections derived from LAMOST (left) and DESI (right). The upper and lower panels show $G-G_{\rm RP}$ and $G_{\rm BP}-G_{\rm RP}$, respectively. Solid black curves mark the combined curve of the three bluest subsamples.}
\label{fig:corrections}
\end{figure*}

Figure~\ref{fig:corrections} compares the correction curves derived from different MS color subsamples. The trends are broadly consistent across color groups in both surveys. 
The magnitude dependence is more pronounced in \(\bprp\) than in \(\grp\), particularly at the faint end. 
Given that the trends for the three bluest subsample groups in Figure~\ref{fig:corrections} are highly consistent, following \citet{Niu2021EDR3}, we adopt the corrections derived from the three bluest subsamples in each survey, shown as black curves in Figure~\ref{fig:corrections}. Given the complementary magnitude coverage of LAMOST and DESI, we use the LAMOST corrections for $10\leq G<17$ and the DESI corrections for $17\leq G\leq19$. 
The two sets of corrections agree to within 1~mmag in both colors over $14\leq G\leq17$. 
The curves diverge toward the brighter or fainter ends, due to the limited numbers of bright stars in the DESI sample and faint stars in the LAMOST sample.
The resulting corrections are listed in Table~\ref{tab:corrections}.
The corrected color is given by
\begin{equation}
C_{\rm corr}=C_{\rm DR4}+\frac{\Delta_C(G)}{1000},
\end{equation}
where \(\Delta_C(G)\) is the additive correction in mmag. For stars outside $10\leq G\leq19$, we recommend using the correction at the nearest magnitude boundary.

Relative to the SCR predictions, the redward offsets in $\grp$ and $\bprp$ decrease from approximately 3.5 and 4.5~mmag at $G\simeq10$ to about 0.6~mmag in both colors at $G\simeq12$.
Over $12\lesssim G\lesssim14$, the offsets remain at approximately zero, with a small discontinuity of about 1~mmag in $\grp$ near $G\simeq13$.
This feature coincides with the $G$-band transition from window class 0 to 1 discussed by \citet{Niu2021DR2}, and \citet{Niu2021EDR3} reported a similar $\sim1$~mmag feature in EDR3.
At fainter magnitudes, the redward offset in $\grp$ increases from near zero at $G\simeq14$ to approximately 2.7~mmag at $G\simeq15.5$, then decreases toward $G\simeq18$.
Over $17\lesssim G\lesssim18$, $\grp$ is almost the same as the SCR prediction.
The redward offset in $\bprp$ increases from near zero at $G\simeq14$ to 7.6~mmag at $G\simeq17.7$.
At $G\gtrsim18$, both redward offsets increase sharply, from approximately 0.9 and 7.5~mmag at $G=18$ to 6.4 and 17.4~mmag at $G=19$ in $\grp$ and $\bprp$, respectively.

\begin{figure*}[!t]
\centering
\includegraphics[width=0.94\textwidth]{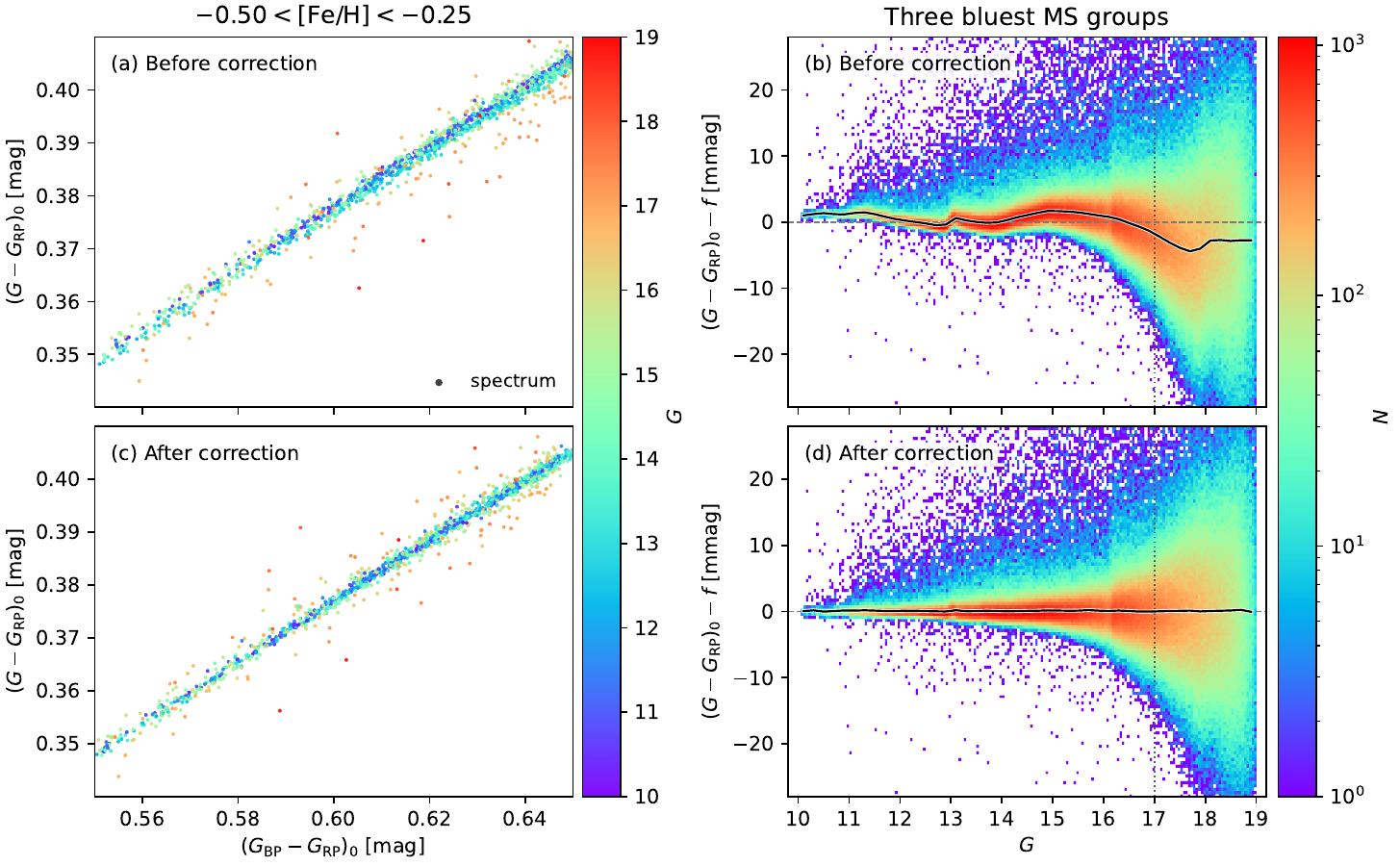}
\caption{MS color distributions before (top) and after (bottom) correction. Panels (a) and (c) show color--color distributions for stars with $-0.50<[\mathrm{Fe/H}]<-0.25$, colored by $G$. Panels (b) and (d) show the vertical displacement from the main-sequence locus at fixed metallicity. The black curves trace the median displacement of the combined sample in 0.2~mag bins.}
\label{fig:locus}
\end{figure*}

To assess the performance of the adopted corrections, we select MS stars from both surveys in the narrow metallicity range $-0.5<\mathrm{[Fe/H]}<-0.25$ and compare their color--color distributions before and after correction. The left panels of Figure~\ref{fig:locus} show a clear magnitude dependence in the uncorrected distributions, which is largely removed after applying the corrections. The right panels quantify this improvement via the displacement $(G-G_{RP})_0-(G-G_{RP})_{0,predict} $ as a function of $G$, before and after correction, where $(G-G_{RP}))_{0,predict}=f((G_{BP}-G_{RP})_0, [Fe/H])$.

Because our SCR analysis calibrates colors rather than individual passbands, it cannot by itself identify which \Gaia\ band(s) drive the observed systematics.
Using Landolt standard stars, Yang et al. (2026, submitted) independently derive magnitude-dependent corrections for the three \Gaia\ DR4 magnitudes and the corresponding colors.
They find little magnitude dependence in the $G$ band, implying that the systematics we detect are likely dominated by the BP and RP bands.
They also report no significant dependence of the color residuals on $\bprp$ at fixed $G$ over $0.6<\bprp<2.0$ (their Figure~2), supporting our decision to model the corrections as functions of $G$ alone.
For a like-for-like comparison, we reconstruct their $\bprp$ corrections from their fitted $G-G_{\mathrm{RP}}$ and $G-G_{\mathrm{BP}}$ relations, and renormalize both sets to zero at $G=13.5$.
The two correction sets agree to within 1~mmag over $11<G<18$, with the largest differences (\(\sim2.6\) and \(\sim1.4\)~mmag in $\grp$ and $\bprp$, respectively) near $G=18.4$.
The larger discrepancy at the bright end likely reflects the limited bright-star coverage in the Yang et al. (2026, submitted) training sample, which includes only five sources with $G<11$.

\section{Summary}\label{sec:summary}

Using stellar color regression (SCR) with LAMOST DR12 and DESI DR1 spectroscopy, we quantify magnitude-dependent systematic offsets in the integrated \Gaia\ DR4 colors \(\grp\) and \(\bprp\) over \(10\lesssim G\leq19\). 
We deredden the colors using reddening estimates from the SFD map and independently calibrated DR4 extinction coefficients that depend on effective temperature and \(E(B-V)\).
To account for dust lying behind nearby stars, we use a three-dimensional dust map (\citealt{Wang2025Dust}) to estimate the foreground fraction of the line-of-sight reddening and rescale the SFD estimates accordingly.
Stars with \(13.3<G<13.7\) define the SCR reference color scale for the LAMOST sample.
For DESI, the intrinsic-color relations are fitted using reference stars with \(16<G<17\), whose colors are first corrected using the LAMOST calibration.
Intrinsic colors at other magnitudes are then predicted separately for the LAMOST and DESI samples using the relations fitted to their respective reference samples.

Relative to the SCR predictions, both colors are systematically redder at $G<12$, with redward offsets that increase toward brighter magnitudes.
Both colors closely follow the SCR predictions over $12\lesssim G\lesssim14$ and are generally redder at fainter magnitudes. We detect a small discontinuity in $\grp$ near $G\simeq13$, likely associated with a change in the observing configuration.
At $G\gtrsim14$, $\bprp$ becomes progressively redder as $G$ increases, whereas the redward of $\grp$ increases as $G$ increase over $14\lesssim G\lesssim15.5$, and decreases as $G$ increase over $15.5\lesssim G\lesssim18$.
Over $17.2\lesssim G\lesssim17.9$, $\grp$ is slightly bluer than predicted, with a maximum blueward offset of $\simeq0.5$~mmag.
Both colors shift sharply redward at $G\gtrsim18$,  reaching maximum of $\simeq6.6$ and $\simeq17.4$~mmag in $\grp$ and $\bprp$, respectively.

We provide empirical, magnitude-dependent additive corrections for both colors by combining LAMOST measurements at \(G<17\) with DESI measurements at \(17\leq G\leq19\).
The effectiveness of these corrections is demonstrated by the improved uniformity of the main-sequence color--color locus at fixed metallicity. 
A comparison with the independent Landolt-based calibration of Yang et al. 2026 (submitted) shows that two works correcton curve agreen within 1 mmag over $11<G<18$, with the largest differences of about 2.6 and 1.4~mmag in \(\grp\) and \(\bprp\), respectively, near $G=18.4$.

The resulting calibration of the relative \Gaia\ DR4 color scale will benefit a range of applications, including measurements of interstellar reddening (e.g., \citealt{Chen2019,ZhangYuan2023,zhang2026}), photometric determinations of stellar temperatures and metallicities (e.g., \citealt{Mucciarelli2021,Xu2022}), and identifications of unresolved binaries (e.g., \citealt{Niu2021Binary,Yinuo2026}).

\begin{acknowledgments}
This work is supported by the National Key R\&D Program of China (2024YFA1611901 and 2024YFA1611601) and the National Natural Science Foundation of China (grants 12222301 and 12173007). 
L.Y. was supported by the Beijing Natural Science Foundation (Grant No.1264072).
This work made use of data from LAMOST (Large Sky Area Multi-Object Fiber Spectroscopic Telescope, also known as the Guoshoujing Telescope) (\url{https://cstr.cn/31118.02.LAMOST}). LAMOST is a Chinese national mega-science facility, operated by National Astronomical Observatories, Chinese Academy of Sciences. We also made use of data from the European Space Agency (ESA) mission {\it Gaia} (\url{https://www.cosmos.esa.int/gaia}), processed by the Gaia Data Processing and Analysis Consortium (DPAC, \url{https://www.cosmos.esa.int/web/gaia/dpac}). Funding for the DPAC has been provided by national institutions, in particular, the institutions participating in the Gaia Multilateral Agreement.
\end{acknowledgments}

\begin{deluxetable*}{rrrr@{\hspace{9pt}}rrrr@{\hspace{9pt}}rrrr@{\hspace{9pt}}rrrr}[p]
\setlength{\tabcolsep}{2.4pt}
\renewcommand{\arraystretch}{0.97}
\tabletypesize{\footnotesize}
\tablecaption{Additive Color Corrections for Gaia DR4\label{tab:corrections}}
\tablehead{
  \multicolumn{12}{c}{LAMOST \(\bigl(G<17\bigr)\)} &
  \multicolumn{4}{c}{DESI \(\bigl(17\leq G\leq19\bigr)\)} \\
  \colhead{\(G\)} & \colhead{\(\Delta_1\)} & \colhead{\(\Delta_2\)} & \colhead{\(\Delta_3\)} &
  \colhead{\(G\)} & \colhead{\(\Delta_1\)} & \colhead{\(\Delta_2\)} & \colhead{\(\Delta_3\)} &
  \colhead{\(G\)} & \colhead{\(\Delta_1\)} & \colhead{\(\Delta_2\)} & \colhead{\(\Delta_3\)} &
  \colhead{\(G\)} & \colhead{\(\Delta_1\)} & \colhead{\(\Delta_2\)} & \colhead{\(\Delta_3\)}
}
\startdata
\(10.075\) & \(-3.460\) & \(-4.497\) & \(-1.037\) & \(12.425\) & \(-0.092\) & \(-0.452\) & \(-0.360\) & \(14.775\) & \(-2.274\) & \(-1.614\) & \(0.661\) & \(17.000\) & \(-0.647\) & \(-4.477\) & \(-3.830\) \\
\(10.125\) & \(-3.453\) & \(-4.387\) & \(-0.935\) & \(12.475\) & \(-0.011\) & \(-0.367\) & \(-0.356\) & \(14.825\) & \(-2.366\) & \(-1.670\) & \(0.697\) & \(17.025\) & \(-0.603\) & \(-4.585\) & \(-3.982\) \\
\(10.175\) & \(-3.379\) & \(-4.169\) & \(-0.789\) & \(12.525\) & \(0.094\) & \(-0.280\) & \(-0.374\) & \(14.875\) & \(-2.435\) & \(-1.700\) & \(0.736\) & \(17.075\) & \(-0.502\) & \(-4.794\) & \(-4.292\) \\
\(10.225\) & \(-3.493\) & \(-4.341\) & \(-0.848\) & \(12.575\) & \(0.163\) & \(-0.292\) & \(-0.455\) & \(14.925\) & \(-2.474\) & \(-1.691\) & \(0.783\) & \(17.125\) & \(-0.354\) & \(-4.990\) & \(-4.636\) \\
\(10.275\) & \(-3.518\) & \(-4.432\) & \(-0.914\) & \(12.625\) & \(0.207\) & \(-0.347\) & \(-0.554\) & \(14.975\) & \(-2.511\) & \(-1.749\) & \(0.761\) & \(17.175\) & \(-0.174\) & \(-5.152\) & \(-4.978\) \\
\(10.325\) & \(-3.483\) & \(-4.381\) & \(-0.899\) & \(12.675\) & \(0.204\) & \(-0.464\) & \(-0.668\) & \(15.025\) & \(-2.531\) & \(-1.806\) & \(0.724\) & \(17.225\) & \(0.024\) & \(-5.275\) & \(-5.300\) \\
\(10.375\) & \(-3.493\) & \(-4.323\) & \(-0.830\) & \(12.725\) & \(0.268\) & \(-0.433\) & \(-0.701\) & \(15.075\) & \(-2.546\) & \(-1.867\) & \(0.679\) & \(17.275\) & \(0.204\) & \(-5.384\) & \(-5.589\) \\
\(10.425\) & \(-3.505\) & \(-4.172\) & \(-0.667\) & \(12.775\) & \(0.388\) & \(-0.311\) & \(-0.699\) & \(15.125\) & \(-2.560\) & \(-1.943\) & \(0.617\) & \(17.325\) & \(0.326\) & \(-5.553\) & \(-5.879\) \\
\(10.475\) & \(-3.316\) & \(-3.630\) & \(-0.314\) & \(12.825\) & \(0.493\) & \(-0.153\) & \(-0.645\) & \(15.175\) & \(-2.571\) & \(-1.991\) & \(0.580\) & \(17.375\) & \(0.430\) & \(-5.783\) & \(-6.213\) \\
\(10.525\) & \(-3.354\) & \(-3.405\) & \(-0.051\) & \(12.875\) & \(0.507\) & \(-0.003\) & \(-0.510\) & \(15.225\) & \(-2.569\) & \(-2.006\) & \(0.563\) & \(17.425\) & \(0.483\) & \(-6.018\) & \(-6.502\) \\
\(10.575\) & \(-3.336\) & \(-3.350\) & \(-0.014\) & \(12.925\) & \(0.279\) & \(-0.022\) & \(-0.302\) & \(15.275\) & \(-2.574\) & \(-2.031\) & \(0.542\) & \(17.475\) & \(0.498\) & \(-6.326\) & \(-6.823\) \\
\(10.625\) & \(-3.289\) & \(-3.471\) & \(-0.182\) & \(12.975\) & \(-0.095\) & \(-0.125\) & \(-0.029\) & \(15.325\) & \(-2.616\) & \(-2.086\) & \(0.531\) & \(17.525\) & \(0.514\) & \(-6.650\) & \(-7.164\) \\
\(10.675\) & \(-3.305\) & \(-3.737\) & \(-0.433\) & \(13.025\) & \(-0.460\) & \(-0.204\) & \(0.257\) & \(15.375\) & \(-2.675\) & \(-2.191\) & \(0.484\) & \(17.575\) & \(0.480\) & \(-7.030\) & \(-7.510\) \\
\(10.725\) & \(-3.161\) & \(-3.720\) & \(-0.559\) & \(13.075\) & \(-0.700\) & \(-0.285\) & \(0.415\) & \(15.425\) & \(-2.723\) & \(-2.329\) & \(0.395\) & \(17.625\) & \(0.474\) & \(-7.335\) & \(-7.808\) \\
\(10.775\) & \(-3.013\) & \(-3.555\) & \(-0.542\) & \(13.125\) & \(-0.710\) & \(-0.294\) & \(0.415\) & \(15.475\) & \(-2.729\) & \(-2.463\) & \(0.265\) & \(17.675\) & \(0.510\) & \(-7.506\) & \(-8.016\) \\
\(10.825\) & \(-2.797\) & \(-3.287\) & \(-0.490\) & \(13.175\) & \(-0.596\) & \(-0.270\) & \(0.326\) & \(15.525\) & \(-2.659\) & \(-2.549\) & \(0.111\) & \(17.725\) & \(0.542\) & \(-7.593\) & \(-8.135\) \\
\(10.875\) & \(-2.659\) & \(-3.101\) & \(-0.441\) & \(13.225\) & \(-0.466\) & \(-0.257\) & \(0.209\) & \(15.575\) & \(-2.539\) & \(-2.522\) & \(0.017\) & \(17.775\) & \(0.491\) & \(-7.731\) & \(-8.222\) \\
\(10.925\) & \(-2.694\) & \(-3.059\) & \(-0.365\) & \(13.275\) & \(-0.357\) & \(-0.210\) & \(0.147\) & \(15.625\) & \(-2.450\) & \(-2.484\) & \(-0.034\) & \(17.825\) & \(0.343\) & \(-7.818\) & \(-8.161\) \\
\(10.975\) & \(-2.661\) & \(-2.773\) & \(-0.112\) & \(13.325\) & \(-0.268\) & \(-0.115\) & \(0.153\) & \(15.675\) & \(-2.412\) & \(-2.512\) & \(-0.100\) & \(17.875\) & \(0.187\) & \(-7.590\) & \(-7.777\) \\
\(11.025\) & \(-2.597\) & \(-2.454\) & \(0.143\) & \(13.375\) & \(-0.190\) & \(-0.057\) & \(0.134\) & \(15.725\) & \(-2.426\) & \(-2.638\) & \(-0.211\) & \(17.925\) & \(-0.128\) & \(-7.393\) & \(-7.265\) \\
\(11.075\) & \(-2.490\) & \(-2.232\) & \(0.259\) & \(13.425\) & \(-0.133\) & \(-0.056\) & \(0.077\) & \(15.775\) & \(-2.401\) & \(-2.686\) & \(-0.285\) & \(17.975\) & \(-0.560\) & \(-7.326\) & \(-6.766\) \\
\(11.125\) & \(-2.447\) & \(-2.121\) & \(0.326\) & \(13.475\) & \(-0.053\) & \(-0.031\) & \(0.022\) & \(15.825\) & \(-2.354\) & \(-2.678\) & \(-0.324\) & \(18.025\) & \(-1.166\) & \(-7.757\) & \(-6.591\) \\
\(11.175\) & \(-2.487\) & \(-2.137\) & \(0.350\) & \(13.525\) & \(0.053\) & \(0.031\) & \(-0.022\) & \(15.875\) & \(-2.304\) & \(-2.629\) & \(-0.326\) & \(18.075\) & \(-1.891\) & \(-8.706\) & \(-6.815\) \\
\(11.225\) & \(-2.393\) & \(-1.896\) & \(0.497\) & \(13.575\) & \(0.157\) & \(0.081\) & \(-0.076\) & \(15.925\) & \(-2.269\) & \(-2.613\) & \(-0.344\) & \(18.125\) & \(-2.516\) & \(-9.770\) & \(-7.255\) \\
\(11.275\) & \(-2.354\) & \(-1.805\) & \(0.549\) & \(13.625\) & \(0.231\) & \(0.100\) & \(-0.131\) & \(15.975\) & \(-2.304\) & \(-2.736\) & \(-0.432\) & \(18.175\) & \(-3.086\) & \(-10.868\) & \(-7.782\) \\
\(11.325\) & \(-2.325\) & \(-1.820\) & \(0.505\) & \(13.675\) & \(0.286\) & \(0.125\) & \(-0.161\) & \(16.025\) & \(-2.328\) & \(-2.839\) & \(-0.510\) & \(18.225\) & \(-3.565\) & \(-11.745\) & \(-8.180\) \\
\(11.375\) & \(-2.284\) & \(-1.846\) & \(0.438\) & \(13.725\) & \(0.317\) & \(0.176\) & \(-0.141\) & \(16.075\) & \(-2.324\) & \(-2.906\) & \(-0.582\) & \(18.275\) & \(-3.943\) & \(-12.451\) & \(-8.508\) \\
\(11.425\) & \(-2.220\) & \(-1.822\) & \(0.397\) & \(13.775\) & \(0.325\) & \(0.219\) & \(-0.106\) & \(16.125\) & \(-2.283\) & \(-2.905\) & \(-0.621\) & \(18.325\) & \(-4.285\) & \(-13.104\) & \(-8.819\) \\
\(11.475\) & \(-2.045\) & \(-1.658\) & \(0.387\) & \(13.825\) & \(0.293\) & \(0.216\) & \(-0.077\) & \(16.175\) & \(-2.155\) & \(-2.811\) & \(-0.656\) & \(18.375\) & \(-4.535\) & \(-13.683\) & \(-9.148\) \\
\(11.525\) & \(-1.852\) & \(-1.448\) & \(0.404\) & \(13.875\) & \(0.222\) & \(0.158\) & \(-0.064\) & \(16.225\) & \(-1.989\) & \(-2.740\) & \(-0.751\) & \(18.425\) & \(-4.804\) & \(-14.273\) & \(-9.469\) \\
\(11.575\) & \(-1.744\) & \(-1.359\) & \(0.385\) & \(13.925\) & \(0.171\) & \(0.162\) & \(-0.009\) & \(16.275\) & \(-1.851\) & \(-2.747\) & \(-0.897\) & \(18.475\) & \(-5.050\) & \(-14.773\) & \(-9.723\) \\
\(11.625\) & \(-1.611\) & \(-1.253\) & \(0.359\) & \(13.975\) & \(0.106\) & \(0.211\) & \(0.105\) & \(16.325\) & \(-1.741\) & \(-2.851\) & \(-1.110\) & \(18.525\) & \(-5.257\) & \(-15.250\) & \(-9.993\) \\
\(11.675\) & \(-1.525\) & \(-1.254\) & \(0.272\) & \(14.025\) & \(0.048\) & \(0.273\) & \(0.226\) & \(16.375\) & \(-1.633\) & \(-2.908\) & \(-1.275\) & \(18.575\) & \(-5.485\) & \(-15.736\) & \(-10.251\) \\
\(11.725\) & \(-1.426\) & \(-1.309\) & \(0.117\) & \(14.075\) & \(-0.023\) & \(0.353\) & \(0.377\) & \(16.425\) & \(-1.568\) & \(-2.991\) & \(-1.422\) & \(18.625\) & \(-5.533\) & \(-16.030\) & \(-10.497\) \\
\(11.775\) & \(-1.215\) & \(-1.147\) & \(0.067\) & \(14.125\) & \(-0.135\) & \(0.387\) & \(0.521\) & \(16.475\) & \(-1.527\) & \(-3.111\) & \(-1.583\) & \(18.675\) & \(-5.632\) & \(-16.096\) & \(-10.465\) \\
\(11.825\) & \(-1.032\) & \(-0.958\) & \(0.074\) & \(14.175\) & \(-0.250\) & \(0.410\) & \(0.661\) & \(16.525\) & \(-1.440\) & \(-3.200\) & \(-1.760\) & \(18.725\) & \(-5.847\) & \(-16.100\) & \(-10.254\) \\
\(11.875\) & \(-0.834\) & \(-0.689\) & \(0.145\) & \(14.225\) & \(-0.379\) & \(0.381\) & \(0.760\) & \(16.575\) & \(-1.346\) & \(-3.257\) & \(-1.910\) & \(18.775\) & \(-6.201\) & \(-16.297\) & \(-10.097\) \\
\(11.925\) & \(-0.715\) & \(-0.550\) & \(0.165\) & \(14.275\) & \(-0.539\) & \(0.256\) & \(0.794\) & \(16.625\) & \(-1.264\) & \(-3.288\) & \(-2.024\) & \(18.825\) & \(-6.622\) & \(-16.796\) & \(-10.173\) \\
\(11.975\) & \(-0.671\) & \(-0.592\) & \(0.079\) & \(14.325\) & \(-0.679\) & \(0.099\) & \(0.779\) & \(16.675\) & \(-1.271\) & \(-3.519\) & \(-2.248\) & \(18.875\) & \(-6.628\) & \(-17.082\) & \(-10.454\) \\
\(12.025\) & \(-0.550\) & \(-0.544\) & \(0.006\) & \(14.375\) & \(-0.822\) & \(-0.051\) & \(0.771\) & \(16.725\) & \(-1.315\) & \(-3.786\) & \(-2.471\) & \(18.925\) & \(-6.574\) & \(-17.255\) & \(-10.681\) \\
\(12.075\) & \(-0.445\) & \(-0.506\) & \(-0.061\) & \(14.425\) & \(-1.000\) & \(-0.236\) & \(0.764\) & \(16.775\) & \(-1.284\) & \(-3.981\) & \(-2.697\) & \(18.975\) & \(-6.473\) & \(-17.389\) & \(-10.916\) \\
\(12.125\) & \(-0.347\) & \(-0.450\) & \(-0.104\) & \(14.475\) & \(-1.182\) & \(-0.442\) & \(0.740\) & \(16.825\) & \(-1.194\) & \(-4.198\) & \(-3.003\) & \(19.000\) & \(-6.397\) & \(-17.420\) & \(-11.023\) \\
\(12.175\) & \(-0.289\) & \(-0.433\) & \(-0.145\) & \(14.525\) & \(-1.365\) & \(-0.644\) & \(0.721\) & \(16.875\) & \(-1.052\) & \(-4.300\) & \(-3.248\) &  &  &  &  \\
\(12.225\) & \(-0.237\) & \(-0.435\) & \(-0.198\) & \(14.575\) & \(-1.582\) & \(-0.918\) & \(0.665\) & \(16.925\) & \(-1.052\) & \(-4.687\) & \(-3.634\) &  &  &  &  \\
\(12.275\) & \(-0.209\) & \(-0.477\) & \(-0.268\) & \(14.625\) & \(-1.777\) & \(-1.125\) & \(0.652\) & \(16.975\) & \(-1.170\) & \(-5.156\) & \(-3.986\) &  &  &  &  \\
\(12.325\) & \(-0.157\) & \(-0.465\) & \(-0.308\) & \(14.675\) & \(-1.964\) & \(-1.305\) & \(0.659\) & \(17.000^{-}\) & \(-1.203\) & \(-5.292\) & \(-4.089\) &  &  &  &  \\
\(12.375\) & \(-0.133\) & \(-0.486\) & \(-0.352\) & \(14.725\) & \(-2.146\) & \(-1.496\) & \(0.650\) &  &  &  &  &  &  &  &  \\
\enddata
\tablecomments{$G$ denotes the \Gaia\ DR4 magnitude, and all corrections are in mmag. $\Delta_1$, $\Delta_2$, and $\Delta_3$ correct $G-G_{\rm RP}$, $G_{\rm BP}-G_{\rm RP}$, and $G_{\rm BP}-G$, respectively, with $\Delta_3=\Delta_2-\Delta_1$. Use the LAMOST entries for $G<17$ and the DESI entries for $17\leq G\leq19$, linearly interpolating between tabulated values. The $17.000^{-}$ entry marks the LAMOST-side limit.}
\end{deluxetable*}

\clearpage
\restartappendixnumbering
\appendix
\renewcommand{\theHequation}{app.\Alph{section}.\arabic{equation}}

\section{DR4 Extinction Coefficients}\label{app:reddening}

Accurate dereddening is essential for measuring intrinsic color trends with magnitude. Because extinction coefficients depend on stellar properties and the photometric passbands, we independently derive DR4 relations for $G_{\rm BP}-G$ and $G_{\rm BP}-G_{\rm RP}$ using the stellar-pair method \citep{Yuan2013,Yuan2015,Sun2022,ZhangYuan2023}.

We construct a LAMOST sample with $4000~{\rm K}\leq T_{\rm eff}<8000~{\rm K}$, $9.5<G<17.5$, $\varpi/\sigma_\varpi>5$, and $\mathrm{RUWE}<1.4$, and require flux \(\mathrm{S/N}>100\) in all three \Gaia\ bands. We define reference stars as lightly reddened objects with $E(B-V)<0.02$~mag and $|Z|>1$~kpc, and targets as more reddened stars with $0.02\leq E(B-V)<0.8$~mag and $|Z|>0.3$~kpc.

For each target, we estimate intrinsic colors from reference stars with similar $T_{\rm eff}$, $\mathrm{[Fe/H]}$, and $\log g$. We use the 64 nearest reference stars in this three-dimensional parameter space, keeping only those with $|\Delta\mathrm{[Fe/H]}|<0.3$~dex, $|\Delta\log g|<0.5$~dex, and $|\Delta T_{\rm eff}|<T_{\rm eff}(3\times10^{-5}T_{\rm eff})^2$. We require at least ten reference stars per fit. We then fit a linear relation between reference-star colors and atmospheric parameters and evaluate it at the target parameters to obtain the intrinsic colors.

To mitigate magnitude-dependent photometric systematics, we apply an initial color correction to both targets and reference stars. The correction is calibrated on lightly reddened LAMOST stars using the revised EDR3 extinction-coefficient relations of \citet{Niu2021EDR3,Niu2021Erratum}. We then iteratively refine the reference-star dereddening and the extinction-coefficient relations until convergence. The final coefficients are obtained from targets with $E(B-V)>0.05$~mag by fitting the median coefficients in $T_{\rm eff}$ and $E(B-V)$ bins with equal weights.

\begin{figure*}[htbp]
\centering
\includegraphics[width=0.84\textwidth]{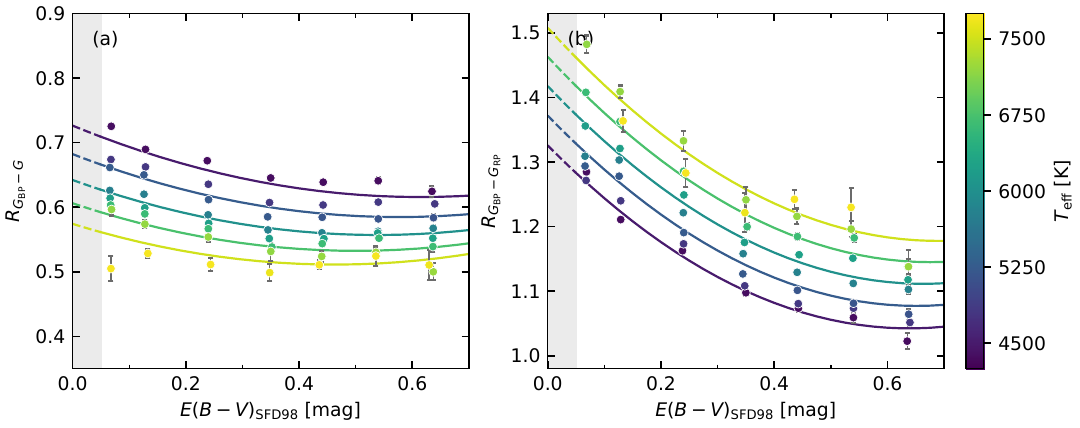}
\caption{Extinction coefficients as a function of effective temperature and reddening for (a) $G_{\rm BP}-G$ and (b) $G_{\rm BP}-G_{\rm RP}$. Points show median coefficients with error bars indicating the fitted dispersions. Curves show the best-fitting relations, and the shaded region marks the low-reddening regime of the SCR samples, where the relations are extrapolated.}
\label{fig:reddening}
\end{figure*}

With $x=(T_{\rm eff}-6000)/1000$ and $y=E(B-V)_{SFD}/(0.2~\mathrm{mag})$, we parameterize the extinction coefficients as
\begin{align}
R_{\mathrm{BP}-G} &= 0.642124 - 0.063258y + 0.011746y^2 - 0.050700x + 0.005889xy + 0.003625x^2,\\
R_{\mathrm{BP}-\mathrm{RP}} &= 1.417453 - 0.184453y + 0.027790y^2 + 0.060697x - 0.004691xy - 0.000371x^2.
\end{align}
Here, $R_C\equiv E(C)/E(B-V)$ is the extinction coefficient for color $C$; the coefficient for $G-G_{\rm RP}$ follows from
$R_{G-\mathrm{RP}}=R_{\mathrm{BP}-\mathrm{RP}}-R_{\mathrm{BP}-G}$. Figure~\ref{fig:reddening} shows the measurements and fits. The relations are calibrated for median cell reddenings of $0.066$--$0.640$~mag and extrapolated to the low-reddening regime of our SCR samples, and are used to deredden the SCR samples throughout this work.

\bibliographystyle{aasjournalv7}
\bibliography{references}

\end{document}